\documentclass[a4paper,11pt]{article}
\usepackage{pos}
\usepackage{float}
\usepackage[symbol]{footmisc}
\renewcommand{\thefootnote}{\fnsymbol{footnote}}

\title{ On the Theoretical Precision of the Luminosity at Future Lepton Colliders}
\centerline{BU-HEPP-26-05, 11/2026}
\author*[a]{B.F.L. Ward}
\author[b]{S. Jadach\footnote[2]{Deceased.}} 
\author[c]{W. Placzek}
\author[b]{M. Skrzypek}
\author[d]{S.A. Yost}

\affiliation[a]{Department of Physics, Baylor University,\\
  Waco, TX, USA}

\affiliation[b]{Institute of Nuclear Physics,\\
Krakow, PL}

\affiliation[c]{Institute of Applied Computer Science, Jagiellonian University,\\
Krakow, PL}

\affiliation[d]{Department of Physics, The Citadel,\\
  Charleston, SC, USA}

\emailAdd{bfl\_ward@baylor.edu}
\emailAdd{wieslaw.placzek@uj.edu.pl}
\emailAdd{maciej.skrzypek@ifj.edu.pl}
\emailAdd{zbigniew.was@ifj.edu.pl}
\emailAdd{yosts1@citadel.edu}

\abstract{While the LEP precision physics requirements on the theoretical precision tag for the respective luminosity were  $0.054 \% (0.061\%)$ at $M_Z$, where the former (latter) LEP result has (does not have) the pairs correction, for the contemplated FCCee, CEPC, and ILC Higgs/EW factories, one needs improvement at $M_Z$ to at least $0.0001\%$ for the theoretical precision tag for the first two of the three factories and ten times worse for the last of the three factories. We discuss the paths one may take to achieve these goals and present an update on the current expectations for both $M_Z$ and proposed higher energy scenarios.}

\FullConference{43rd International Conference on High Energy Physics (ICHEP2026)\\
30 July to 5 August , 2026\\
Natal, Brazil\\}

\begin{document}
\maketitle

\section{Introduction, Lumi Basics}
\begin{figure}[htp!]
\begin{center}
\setlength{\unitlength}{1in}
\begin{picture}(6,3.5)(0,0)
\put(0.5,1.5){\includegraphics[width=5in]{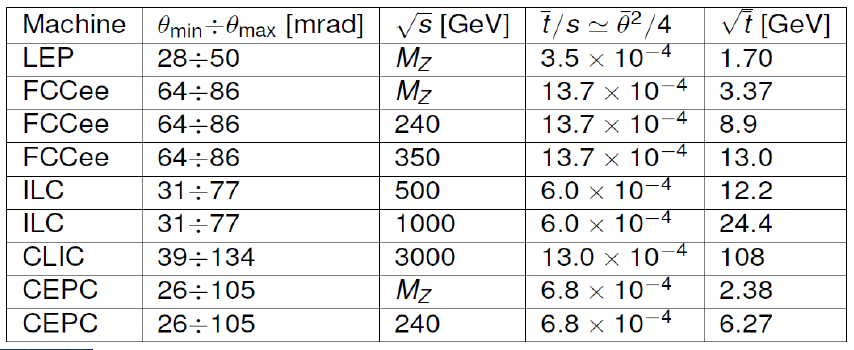}}
\end{picture}
\end{center}
\vspace{-42.5mm}
\caption{Comparison of detector acceptances for previous and possible future lepton colliders.}
\label{fig1}
\end{figure}

The Bhabha cross-section depends on the detector's acceptance as we illustrate with the formula
\begin{equation}
\sigma_{\cal L}\simeq 4\pi \alpha^2\Large(\frac{1}{|t|_{min}} - \frac{1}{|t|_{max}}\Large)=4\pi \alpha^2\Large(\frac{|t|_{max}-|t|_{min}}{\bar{t}^2}\Large),\; \bar{t}\equiv \sqrt{|t|_{min}|t|_{max}}.
\label{eq1}
\end{equation}
The suppression factor between s- and t-channel contributions is given by $\bar{t}/s$ where $\bar{t}$ is the characteristic scale of the process. The comparison of the  suppression factor, generically at the per mille level, for previous and possible future lepton colliders is shown in Fig.~\ref{fig1}.\par
A summary of the current situation regarding forecasts for future colliders is presented in Ref.~\cite{radcor25-bflw}. Underlying the latter discussion is the fact that the 
${\cal O}(\alpha^2L)$ and ${\cal O}(\alpha^3L^3)$ corrections are known from Refs.~\cite{Jadach:1995hy,bhlumi-precision:1998,Jadach:1999pf} and Ref.~\cite{Jadach:1996ir}, respectively, where $L = \ln\frac{|t|}{m_e^2}$ is the usual big log in an obvious notation. In the next section, we extend the discussion to
address the expected~\cite{cgrojean-2022} $\sim 5 \times 10^{12} Z$'s that would obtain at FCCee. Section 3 contains our concluding remarks.\par
\section{Current Situation, Related to LEP and Beyond}
\begin{figure}[h!]
\begin{center}
\setlength{\unitlength}{1in}
\begin{picture}(6,1.4)(0,0)
\put(0.0,.5){\includegraphics[width=3in,height=1.15in]{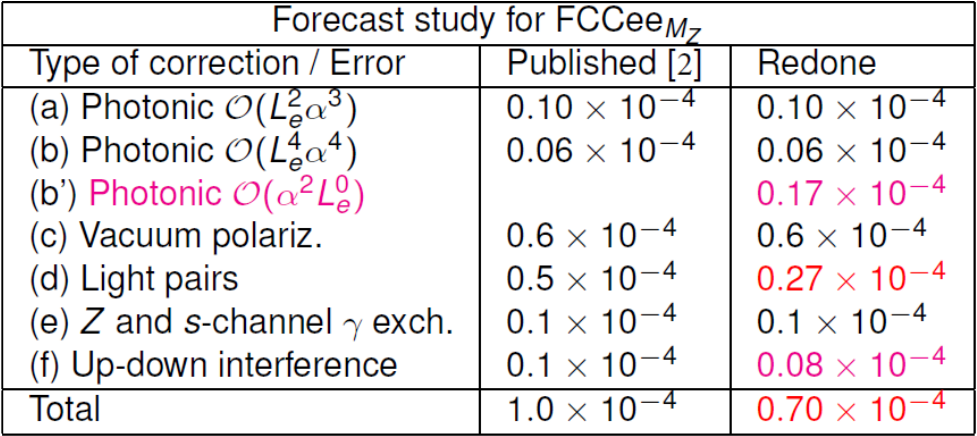}}
\put(3,.5){\includegraphics[width=3in,height=1.165in]{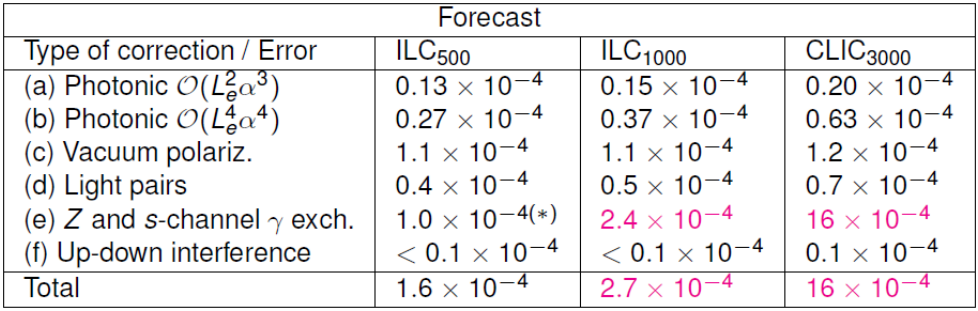}}
\end{picture}
\end{center}
\vspace{-19.5mm}
\caption{On the left, lumi theory outlook when redone as in Refs.~\cite{fcc2023wkshpms,skrzypek-2023mttd} -- lattice~\cite{latt1,latt2,latt3} treatment of (c) could reduce it by $\sim 6\; {\rm to}\; 60$. On the right, expectations for higher energies.}
\label{fig3}
\end{figure}

Exploiting the suppression between s- and t-channel contributions, we have shown in Refs.~\cite{Jadach:2018jjo,Jadach:2021ayv,fcc2023wkshpms,skrzypek-2023mttd,Placzek:2026hvx} that we have a path to 0.01\% precision for our BHLUMI~\cite{bhlumi2:1992,bhlumi4:1996} MC and, more recently, that the path to 0.001\% is open. We illustrate this in Fig.~\ref{fig3}, wherein we also show expectations for the higher energies. The key issue remains the availability of funding for the required resources, which presumably hinges on the as-yet-to-be-made decision to move forward with a specific Higgs/EW Factory option. 
Here, we expand our discussion to address the expected $\sim 5 \times 10^{12} Z$'s that would obtain at FCCee.  See also Refs. ~\cite{banerjee-2021,frixione-laenen-2022} for related parallel efforts, for example.\par
Specifically, concerning the error shown for the $(\gamma_s + Z_s + \gamma_t + Z_t)^{\otimes^2} $ EW interferences in Fig.~\ref{fig3} would be reduced to ${\cal O} (\alpha^3_{EW})$ with the accompanying $\bar{t}/s$ supression with the implementation of the complete ${\cal O} (\alpha^2_{EW})$ corrections in CEEX~\cite{Jadach:2000ir} in BHLUMI. The analogous remark applies to the missing photonic up-down interference in BHLUMI -- complete ${\cal O}(\alpha^2)$ CEEX implementation in BHLUMI render the attendant error negligible.\par
The vacuum polarization error shown in Fig.~\ref{fig3} does not take into account the recent progress in lattice methods~\cite{latt1,latt2,latt3,latt4,Jegerlehner:2026zwk}. What we can see is that, from 2017 to 2024, the respective error from the BMW collaboration~\cite{latt4} was reduced by a 
factor of 5.7. This implies that, by 2040, a factor of $\sim 60$ is in play.\par
The error on the fermion pairs shown in Fig.~\ref{fig3} with the treatment following Ref.~\cite{pjnt-stj-2019} would be improved with ${\cal O}(\alpha)$ 4f corrections~\cite{den-ditt-ro-wie-2005}. This error would be reduced to the regime $\leq  0.8\times 10^{-6}.$ \par
The photonic corrections, items a, b, and b' in Fig.~\ref{fig3}, will need to be included in BHLUMI. Specifically, the ${\cal O}\left(\frac{\alpha}{\pi}, \frac{\alpha}{\pi}L, \left(\frac{\alpha}{\pi}\right)^2, \left(\frac{\alpha}{\pi}\right)^2L, \left(\frac{\alpha}{\pi}\right)^3L^2, \left(\frac{\alpha}{\pi}\right)^3L^3,
 \left(\frac{\alpha}{\pi}\right)^4L^4\right)$  corrections will need to be added to BHLUMI.  This improvement will move the error on photonic corrections to $0.3\times 10^{-6}$ regime.  In this way, we have a path to $0.0001\%$ precision for BHLUMI by the $\sim$ 2040 time-frame of the FCCee.\par
An alternative possibility for precision luminometry at the FCCee (or any other EW/Higgs Factory) is the process $e^+e^- \rightarrow \gamma \gamma$~\cite{Carloni-C:2019,jam:2206}. The expected statistical precision is $\sim 2 \times 10^{-5}$. To match this precision, the exact ${\cal O}(\alpha^2)$ QED and EW corrections would be needed, as well as the ${\cal O}\left(\frac{\alpha}{\pi}\right)^3L^3$ corrections. The advantages are no dependence on hadronic vacuum polarization uncertainty at the aforementioned level of precision and no sensitivity to the detector geometry at the micron level since the measurement is made with wide angles. It does have a large background from wide-angle Bhabhas (a factor of 100 relative to the signal) which then has to be controlled. New physics may also be a factor and has to be controlled as well. It will soon be available in KKMC at the exact NLO level~\cite{bmad:2026}.\par
When we look at the higher energy colliders in Fig.~\ref{fig3},  we see a dramatic loss in precision due to the EW ${\cal O}(\alpha^2)$ uncertainty in item (e). Indeed, at 3 TeV
the loss of precision is such that the dominant ${\cal O}(\alpha^2_{EW})$ corrections and CEEX resummation are mandatory.\par
\begin{figure}[htp!]
\begin{center}
\setlength{\unitlength}{1in}
\begin{picture}(6,3.5)(0,0)
\put(0.5,1.5){\includegraphics[width=5in]{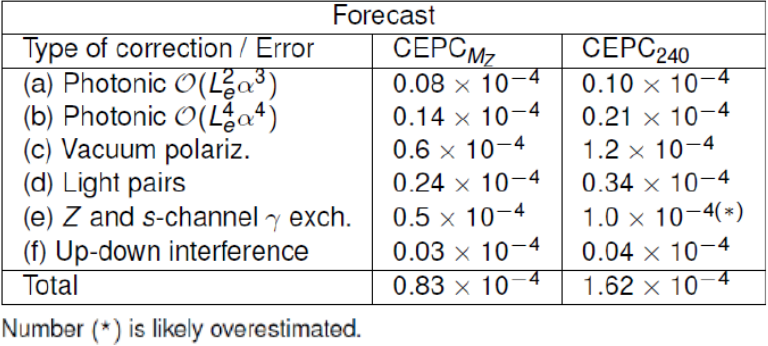}}
\end{picture}
\end{center}
\vspace{-42.5mm}
\caption{Expectations for the CEPC lumi error from BHLUMI with improvements as illustrated in Fig.~\ref{fig3}. }
\label{fig4}
\end{figure}

For completeness, we show in Fig.~\ref{fig4} the precision expectations for the CEPC. 
As in Fig.~\ref{fig3}, the safety factors were removed in lines (d), (f), and "Total" of the column "${\rm CEPC}_{M_Z}$\!" relative to the analysis in Ref.~\cite{Jadach:2018jjo}. 
There is no entry for the technical error. Line (e) is reduced by at factor of 2 compared to the analysis in Ref.~\cite{Jadach:2018jjo} due to the reduced momentum transfer
and differs from the $0.1 \times 10^{-4}$ used for ${\rm FCCee}_{M_Z}$. The errors are added in quadrature. If we apply the same improvement steps in the CEPC case as we outlined above relative to the analysis in Fig.~\ref{fig3}, the regime of $0.0001\%$ precision would also obtain for BHLUMI at ${\rm CEPC}_{M_Z}$.\par
\section{Summary Remarks}
The primary conclusion is that, with proper support, the theory needs for precision luminometry at the FCCee, CEPC, and LCF can be met. We have
discussed the steps involved therein. Presumably, after a decision is actually taken to build one of the Higgs/EW factories, the appropriate support for
bringing these steps to fruition will obtain.\par
\section*{Acknowledgments}
One of us (B.F.L.W)  thanks Prof. U. Wiedemann for the support and kind hospitality of the CERN TH Department. This work has been supported by the National Science Centre (NCN), Poland under the grant No. 2023/50/A/ST2/00224. S.A. Yost was supported in part by a grant from the Citadel Foundation. \par
\bibliography{Tauola_interface_design}{}
\bibliographystyle{utphys_spires}

\end{document}